\documentclass[conference,10pt]{IEEEtran}
\usepackage{graphicx}
\usepackage{amsmath}
\usepackage{amsmath,amssymb,amsfonts}
\usepackage{algorithm}
\usepackage{algpseudocode}
\usepackage{amsmath}
\usepackage{amssymb}
\usepackage{subcaption}
\usepackage[font=footnotesize,labelfont=bf]{caption}
\usepackage[letterpaper, top=0.7in, bottom=1in, left=0.625in, right=0.625in]{geometry}
\title{Resource Allocation in O-RAN Wireless Systems Using Multi-Agent Reinforcement Learning}
\author{ Fardad Rahkheir$^{**}$, Mojdeh Karbalaeimotaleb$^{\dagger}$, Tarik Taleb$^*$, Chafika Benza\"{i}d$^{\dagger\dagger}$ \\
\IEEEauthorblockA{ $^{**}$School of ECE, University of Shahed, $^\dagger$Nokia Company, Finland, \\ $^*$Ruhr University Bochum, Germany, $^{\dagger\dagger}$University of Oulu, Oulu, Finland.} \\
Email: \{fardad.rahkheir\}@shahed.ac.ir,  \{mojdeh.karbalaeimotaleb\}@nokia.com, \\ \{tarik.taleb\}@ruhr-uni-bochum.de, \{chafika.benzaid,\}@oulu.fi
}

\begin{document}

\maketitle
\begin{abstract}
This paper presents a deep reinforcement learning (DRL) framework for joint physical resource block (PRB) and power allocation in Open Radio Access Network (O-RAN) downlink systems. Unlike prior studies limited to conventional RANs or centralized DRL, the proposed framework employs O-RAN-native DRL agents based on Advantage Actor-Critic (A2C), Proximal Policy Optimization (PPO), Soft Actor-Critic (SAC), and Diffusion-Actor Proximal Policy Optimization (DPPO), integrated with the Near-Real-Time RAN Intelligent Controller (Near-RT RIC) and open interfaces to support distributed multicell coordination and real-time control. Both single-cell and multi-cell (multi-agent) implementations are evaluated against convex optimization and heuristic methods. Simulation results demonstrate significant improvements in spectral efficiency and resource utilization while maintaining low coordination overhead. Focusing on enhanced mobile broadband (eMBB), the proposed framework provides a representative platform for intelligent O-RAN resource management and establishes a practical foundation for extending AI-native RAN control to Ultra-Reliable Low-Latency Communications (URLLC), massive Machine-Type Communications (mMTC), and future 5G/6G services.
\end{abstract}

\section{Introduction}

As wireless networks evolve toward 5G and 6G, efficient resource allocation becomes increasingly critical. Enhanced mobile broadband (eMBB), ultra-reliable low-latency communications (URLLC), and massive machine-type communications (mMTC) impose diverse requirements, with eMBB demanding high spectral efficiency and dynamic scheduling. The Open Radio Access Network (O-RAN) architecture addresses these challenges by disaggregating RAN functions and enabling software-driven control \cite{oranSlice, ORANArch, agarwal2025open}. Joint physical resource block (PRB) and transmit power allocation remains a challenging optimization problem. Deep reinforcement learning (DRL) provides a model-free solution by learning resource allocation policies through interaction with the network. While on-policy algorithms such as Advantage Actor--Critic (A2C) and Proximal Policy Optimization (PPO), together with the off-policy Soft Actor--Critic (SAC), have shown promising results, their comprehensive evaluation for O-RAN-based eMBB resource allocation is still limited \cite{benmadani2025deep, ebrahimi2024resource}. In O-RAN, the RAN Intelligent Controller (RIC) executes AI/ML applications through Near-RT components using modular xApps, enabling adaptive PRB and power allocation \cite{motalleb2023moving, motalleb2025towards}. Recent studies have explored DRL for wireless optimization. Mehdaoui and Abouaomar \cite{mehdaoui2024dynamics} investigated on- and off-policy DRL for latency-constrained O-RAN, Malhotra \textit{et al.} \cite{malhotra2025deep} demonstrated faster convergence than centralized optimization, Srinivasan \textit{et al.} \cite{srinivasan2024multi} proposed a multi-agent LSTM-based framework, Tsampazi \textit{et al.} \cite{tsampazi2023comparative} surveyed DRL-based xApps for QoS-aware traffic slicing, and Alwarafy \textit{et al.} \cite{alwarafy2022hierarchical} introduced hierarchical multi-agent DRL for RAT selection and power allocation. However, a unified study of joint PRB and power allocation for O-RAN-based eMBB is still lacking.\\
\noindent To address this gap, we propose an O-RAN-native DRL framework integrating A2C, PPO, DPPO and SAC with the Near-RT RIC for distributed resource management. The framework supports both single-agent and multi-agent operation and, unlike DQN-based methods, naturally handles continuous power control and high-dimensional resource allocation \cite{rezazadeh2023multi, betalo2023multi, sohaib2025optimizing}. System-level evaluations demonstrate improved spectral efficiency and resource utilization over convex optimization and heuristic baselines. The main contributions of this paper are as follows:
\begin{itemize}
\item We propose an O-RAN-native DRL framework integrating A2C, PPO and SAC with the Near-RT RIC for joint PRB and power allocation in multi-cell networks.
\item We extend the PPO method by replacing its conventional actor network with a diffusion-based policy generator, termed Diffusion-Actor Proximal Policy Optimization (DDPO), and evaluate its performance against conventional non-diffusion-based DRL agents in an O-RAN wireless system.
\item We develop single-agent and multi-agent DRL schemes for intra-cell optimization and inter-cell interference mitigation compliant with 3GPP specifications.
\item Simulations demonstrate superior spectral efficiency and resource utilization over conventional optimization and heuristic methods.
\item We analyze computational complexity and deployment feasibility, confirming real-time suitability for O-RAN.
\end{itemize}

The remainder of this paper is organized as follows. Section~\ref{system} presents the system model, Section~\ref{prob} formulates the optimization problem, Section~\ref{proposed} describes the proposed framework, Section~\ref{numerical} presents the simulation results, and Section~\ref{conclud} concludes the paper.

\section{System Model and Problem Formulation}\label{system}

\begin{figure}
	\begin{center}
		\includegraphics[scale=0.27]{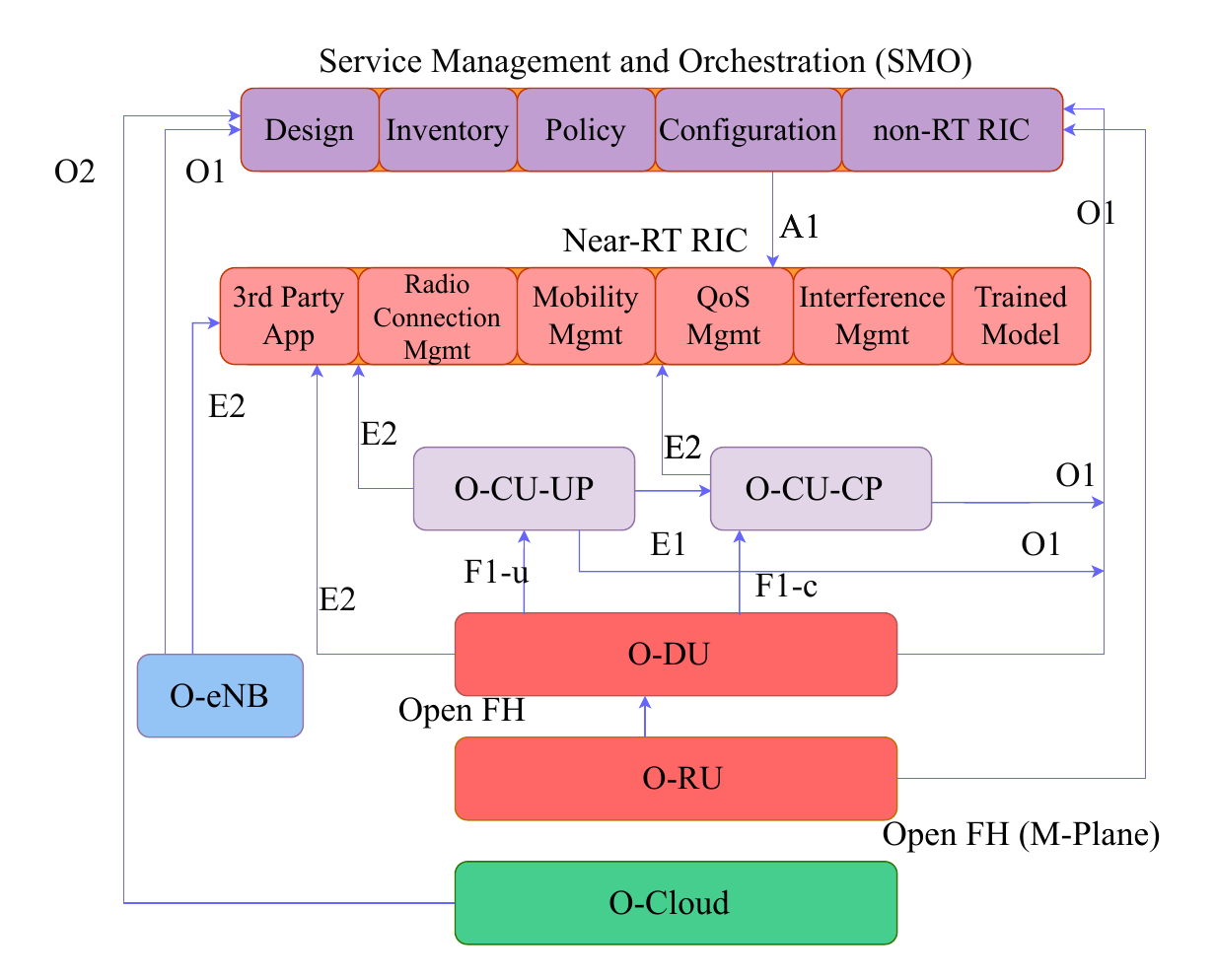}
		\caption{O-RAN architecture}\label{fig:fig1} \vspace{-5mm}
	\end{center}
\end{figure}

We consider a wireless communication system in the downlink comprising $M+1$ cell sites (or logical Base Stations, $\mathrm{BS}_m$) where $m \in \mathcal{M} = \{0,1,\dots,M\}$. Each $\mathrm{BS}_m$ is disaggregated into an O-RAN Radio Unit (O-RU), an O-RAN Distributed Unit (O-DU), and an O-RAN Centralized Unit (O-CU). Each logical BS serves $K$ User Equipments (UEs). The system operates under the O-RAN architecture, as shown in Fig. \ref{fig:fig1}, where intelligent scheduling and power allocation are managed within the Near-RT RIC, primarily through specialized applications known as xApps. These xApps leverage advanced Machine Learning ($\mathrm{ML}$) techniques, such as pre-trained DRL models, to derive optimal control policies. The Near-RT RIC operates within a control loop time scale of 10ms to 1s, providing near-real-time control and optimization. It communicates these high-level policy commands to the O-DU via the E2 interface. Subsequently, the O-DU executes the fine-grained, sub-millisecond control actions, including per-Transmission Time Interval (TTI) scheduling and transmission decisions. This wireless system is based on the 3GPP 5G new radio (NR) standard and the O-RAN framework for enhanced Mobile Broadband specifications \cite{3gpp38901}. Each BS \(m\) has a total transmit power budget \(P_{\mathrm{tot}}^{(m)}\), and the system total bandwidth \(B_{\mathrm{tot}}\) is divided into \(N_{\mathrm{RB}}\) orthogonal resource blocks (RBs) where each bandwidth is defined as $B_{\mathrm{RB}} = \frac{B_{\mathrm{tot}}}{N_{\mathrm{RB}}}.$ The serving BS is denoted by \(m\), while the remaining BSs act as interfering cells that lead to inter-cell interference. We define the RB assignment indicator as \(a_{k,n}^{(m)} \in \{0,1\}\), where \(a_{k,n}^{(m)} = 1\) if RB \(n\) is assigned to user \(k\) by BS \(m\). Furthermore, \(p_{k,n}^{(m)} \geq 0\) denotes the transmit power allocated by BS \(m\) to user \(k\) on RB \(n\). Each RB can be assigned to at most one user per BS due to the orthogonal scheme, and it can be represented as shown as $\sum_{k=1}^K a_{k,n}^{(m)} \leq 1, \quad \forall n=1,\dots,N_{\mathrm{RB}}, \quad \forall m=0,\dots,M$. Moreover, the total power constraint at the serving BS can be defined as $\sum_{k=1}^K \sum_{n=1}^{N_{\mathrm{RB}}} p_{k,n}^{(m)} \leq P_{\mathrm{tot}}.$

\noindent The effective channel amplitude between BS \(m\) and UE \(k\) follows a 3GPP TR 38.901 UMa hybrid model as indicated in \cite{3gpp38901}. Let \(d_k^{(m)}\) denote the distance in meters between BS \(m\) and UE \(k\), and \(f_c\) the carrier frequency . The large-scale path loss is modeled as $\mathrm{PL}_k^{(m)}(\mathrm{dB}) = 32.4 + 20\log_{10}\big(f_c/\text{1 GHz}\big) + 30\log_{10}(d_k^{(m)}),$ \noindent and then converted to linear scale by \(L_k^{(m)} = 10^{-\mathrm{PL}_k^{(m)}(\mathrm{dB})/10}\). Additionally, small-scale fading is modeled as Rayleigh with parameter \(\sigma_f\) defined as $f_{k,n}^{(m)} \sim \mathrm{Rayleigh}(\sigma_f),$ and the log-normal shadowing with parameter \(\sigma_{\mathrm{sh}}\) defined as $s_{k}^{(m),\mathrm{dB}} \sim \mathcal{N}(0,\sigma_{\mathrm{sh}}^2),$ with linear factor \(S_k^{(m)} = 10^{s_k^{(m),\mathrm{dB}}/10}\). Hence, the effective channel amplitude can be expressed as $h_{k,n}^{(m)} = \sqrt{L_k^{(m)}} \; f_{k,n}^{(m)} \; \sqrt{S_k^{(m)}}.$ Now, the signal-to-interference-plus-noise ratio (SINR) received for UE \(k\) on RB \(n\) served by BS \(m\) can be calculated as, \begin{equation}\label{eq8} \gamma^{(m)}_{k,n} = \frac{a_{k,n}^{(m)} p_{k,n}^{(m)} |h_{k,n}^{(m)}|^2}{\sum_{l\neq m} \sum_{j=1}^{K} a_{j,n}^{(l)} p_{j,n}^{(l)} |h_{k,n}^{(l)}|^2 + N_0 B_{\mathrm{RB}}}, \end{equation}
where \(N_0\) denotes the noise power spectral density (W/Hz). The numerator of Eq. (\ref{eq8}) represents the desired signal power from the serving BS, while the denominator includes the noise power and inter-cell interference from all other BSs transmitting on RB \(n\). Due to orthogonal RB allocation within each BS, there is no intra-cell interference. Therefore, the achievable rate for UE \(k\) in the serving BS $m$ can be expressed as $R_k^{(m)} = \sum_{n=1}^{N_{\mathrm{RB}}} a_{k,n}^{(m)} B_{\mathrm{RB}} \log_2 \big(1 + \gamma^{(m)}_{k,n}\big).$ \\

\section{Problem Formulation}\label{prob}
\noindent In this paper, we aim to jointly allocate power and resource blocks at the serving BS while maximizing the sum-throughput considering the minimum QoS rate requirement and total transmit power constraint. Thus, the optimization problem can be generally expressed as,
{\small
\allowdisplaybreaks
\begin{align}\label{eq10}
\underset{\{p_{k,n}^{(m)},a_{k,n}^{(m)}\}}{\text{maximize}} \quad & \sum_{m=0}^M \sum_{k=1}^K \sum_{n=1}^{N_{\mathrm{RB}}} a_{k,n}^{(m)} B_{\mathrm{RB}} \log_2\big(1 + \gamma^{(m)}_{k,n}\big) \\[4pt]
\text{s.t.} \quad
& \mathbf{C1:} \sum_{k=1}^K \sum_{n=1}^{N_{\mathrm{RB}}} p_{k,n}^{(m)} \le P^{(m)}_{\mathrm{tot}} \quad \forall m, \quad p_{k,n}^{(m)} \ge 0, \quad \forall k,n,m, \nonumber \\[4pt]
& \mathbf{C2:} \sum_{k=1}^K a_{k,n}^{(m)} \le 1 \quad \forall n,m, \quad a_{k,n}^{(m)} \in \{0,1\}, \quad \forall k,n,m, \nonumber \\[4pt]
& \mathbf{C3:} \sum_{n=1}^{N_{\mathrm{RB}}} a_{k,n}^{(m)} B_{\mathrm{RB}} \log_2\big(1 + \gamma^{(m)}_{k,n}\big) \ge R_{k,\mathrm{min}}^{(m)}, \quad \forall k,m. \nonumber
\end{align}
}
\noindent where $\mathbf{C1}$ represents the total transmit power constraint at the serving BS, constraint $\mathbf{C2}$ is the resource block binary variable constraint and $\mathbf{C3}$ indicates the minimum QoS rate requirement for the user $k$. The SINR term in Eq. (\ref{eq10}) introduces non-convexity in the power variables and the binary variables \(a_{k,n}^{(m)}\), and makes the problem mixed-integer. Moreover, both the objective function and the constraints involve non-linear functions of \(p_{k,n}^{(m)}\) and the integer variables \(a_{k,n}^{(m)}\). Therefore, the optimization problem formulated in Eq. (\ref{eq10}) is a Mixed-Integer Nonlinear Programming (MINLP) problem with non-convexity, for which no exact solution exists. To address this challenge, we propose leveraging DRL Actor-Critic methods to efficiently approximate the optimal solution.
\section{Proposed Method}\label{proposed}
Reinforcement Learning is a sequential decision-making framework where an agent learns to interact with an environment to maximize cumulative reward. At each discrete time step \(t\), the agent observes a state \(s_t \in \mathcal{S}\), selects an action \(a_t \in \mathcal{A}\) according to a policy \(\pi(a_t|s_t)\), and receives a scalar reward \(r_t = r(s_t, a_t)\). Then, the environment transitions to the next state \(s_{t+1}\) based on unknown dynamics, where the agent's goal is to find an optimal policy \(\pi^*\) to maximize the expected discounted cumulative reward is shown as $J(\pi) = \mathbb{E}_{\pi} \left[ \sum_{t=0}^{\infty} \gamma^t r_t \right],$ where \(\gamma \in [0,1)\) is the discount factor emphasizing future rewards. In our proposed wireless environment, the DRL problem is formulated as follows:
\begin{itemize}
    \item \textbf{State} \(s_t\): The agent observes the state vector at time \(t\) which includes
    $     s_t = \big[ \underbrace{h_1, \ldots, h_K}_{\text{channel gains}},   \underbrace{rb_1, \ldots, rb_K}_{\text{RB allocations}},  \underbrace{R_1, \ldots, R_K}_{\text{Normalized throughput}} \big], $
    where \(h_k\) is the effective channel gain for user \(k\), \(rb_k\) is the fraction of resource blocks assigned to user \(k\), and \(R_k\) is the normalized rate of user $k$.
    \item \textbf{Action} \(a_t\): A continuous vector consisting of power and RB allocation fractions for each user is $ a_t = \big[ \underbrace{p_1, \ldots, p_K,}_{power} \; \underbrace{rb_1, \ldots, rb_K}_{RBs} \big],$ where \(p_k \geq 0\) are the values of raw power allocation normalized to satisfy \(\sum_{k=1}^K p_k = P_{\mathrm{tot}}\), and \(rb_k \geq 0\) are normalized RB allocation fractions satisfying \(\sum_{k=1}^K rb_k = 1\). Although the actor network generates continuous scheduling scores, a deterministic mapping is applied to power allocation at each decision epoch. Specifically, for each RB \(n\), the user corresponding to the maximum scheduling score is selected and assigned the RB. Consequently, the resulting RB allocation satisfies $a^{(m)}_{k,n} \in \{0,1\},$ and $\sum_{k} a^{(m)}_{k,n} = 1,$ ensuring consistency with the original MINLP formulation.

\item \textbf{Reward} \(r_t\): The reward is designed to guide the agent towards maximizing system sum-throughput while satisfying QoS constraints and efficiently utilizing power and RBs. To this end, $\mathrm{throughput}_\mathrm{Mbps}$ is measured in Mbps as $ \frac{1}{10^6} \sum_{k=1}^K R_k$, representing the aggregate throughput across all $K$ users. $\mathrm{QoS\; satisfaction}$ is defined as $\frac{K -\text{violations}}{K}$, quantifying the fraction of users meeting their minimum rate requirements. $\mathrm{power\; efficiency}$ is calculated as $\min\left(1, \frac{\sum_k p_k}{P_{\mathrm{tot}}}\right)$, ensuring normalized power utilization relative to the total available power $P_{tot}$. $\mathrm{RB\; efficiency}$ is measured as $\min\left(1, \sum_k rb_k \right)$, representing the normalized utilization of available spectrum resources. $\mathrm{QoS\; violations}$ counts users with rates below $R_k^{\min}$, $\alpha_i$ denotes the penalty coefficient, where $i=1, \dots,5 $. Finally, the reward is calculated as,
    \begin{equation}\label{eq:reward}
    \begin{aligned}
    r_t = \ & \alpha_1 \times \mathrm{throughput}_\mathrm{Mbps} + \alpha_2 \times \mathrm{QoS\; satisfaction} \\
    & + \alpha_3 \times \mathrm{power\; efficiency} + \alpha_4 \times \mathrm{RB\; efficiency} \\
    & - \alpha_5 \times \mathrm{QoS\; violations},
    \end{aligned}
    \end{equation}

\end{itemize}
This reward formulation serves as a smooth surrogate for the original mixed-integer nonlinear optimization problem, balancing throughput maximization, QoS requirement, and resource efficiency. In the subsections below, a brief explanation of different Actor-Critic DRL methods is provided.

\subsection{Soft Actor-Critic Method}
Soft Actor--Critic (SAC) is a model-free, off-policy Actor--Critic algorithm for discrete, continuous, and hybrid action spaces. Unlike conventional DRL methods that maximize only the expected reward, SAC optimizes a maximum-entropy objective, improving exploration and robustness in complex tasks such as wireless resource allocation. A detailed description of SAC is provided in \cite{haarnoja2018sac}.

\begin{figure*}[t]
\scriptsize
    \centering
    \begin{subfigure}[b]{0.26\textwidth}
        \centering
        \includegraphics[width=0.95\linewidth]{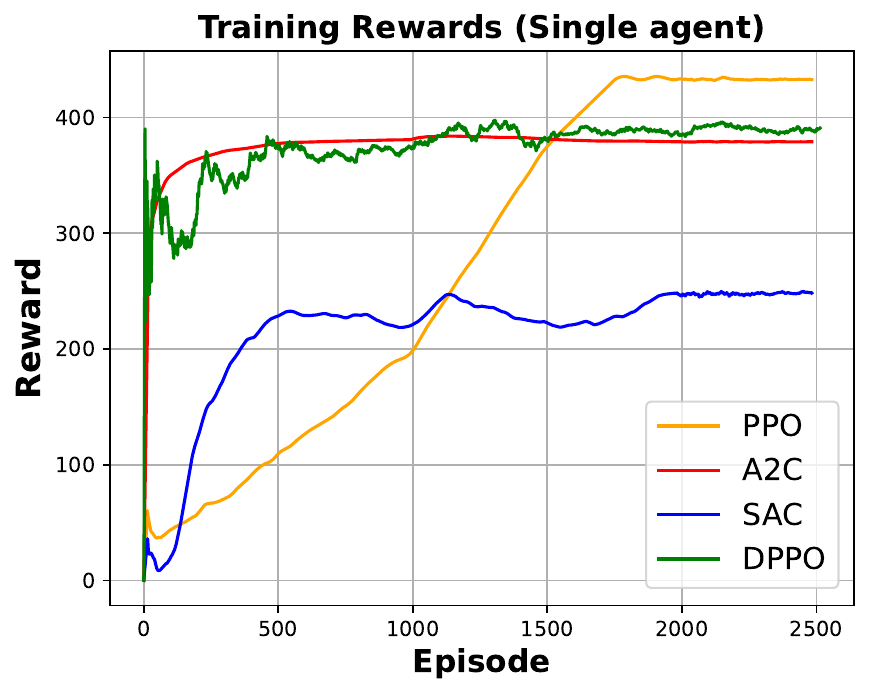}
        \caption{\;\;Training rewards of SAC, PPO, DPPO and A2C for 5 Users (Single agent).}
        \label{fig1}
    \end{subfigure}
    \hfill
    \begin{subfigure}[b]{0.33\textwidth}
        \centering
        \includegraphics[width=0.8\linewidth]{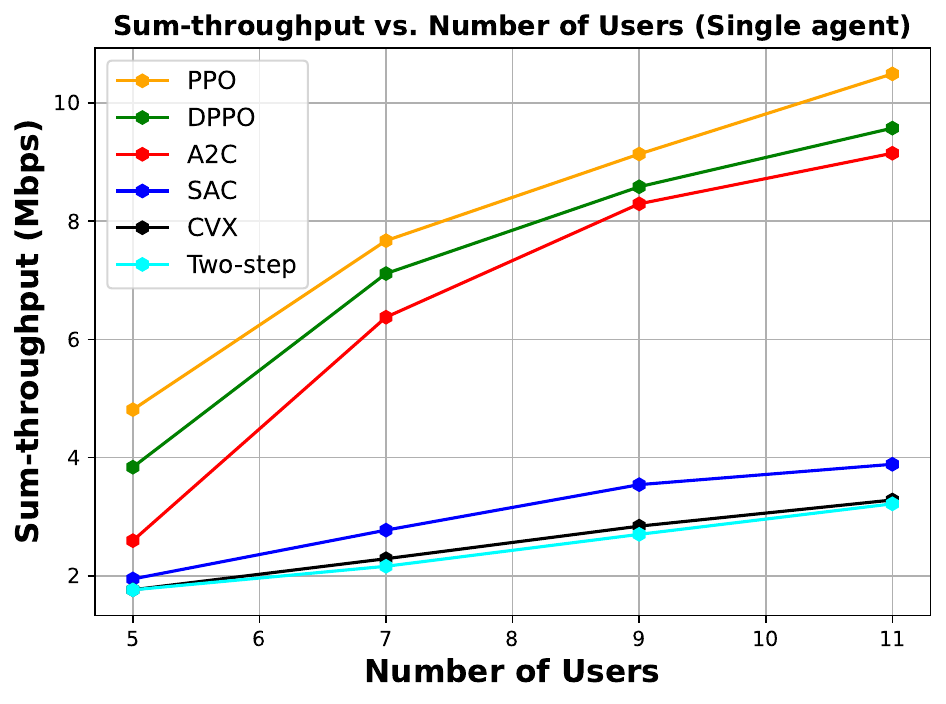}
        \caption{\;\; Comparing Sum-throughput vs. Number of Users for DRL Methods and baselines (Single agent).}
        \label{fig2}
    \end{subfigure}
    \hfill
    \begin{subfigure}[b]{0.33\textwidth}
        \centering
        \includegraphics[width=0.75\linewidth]{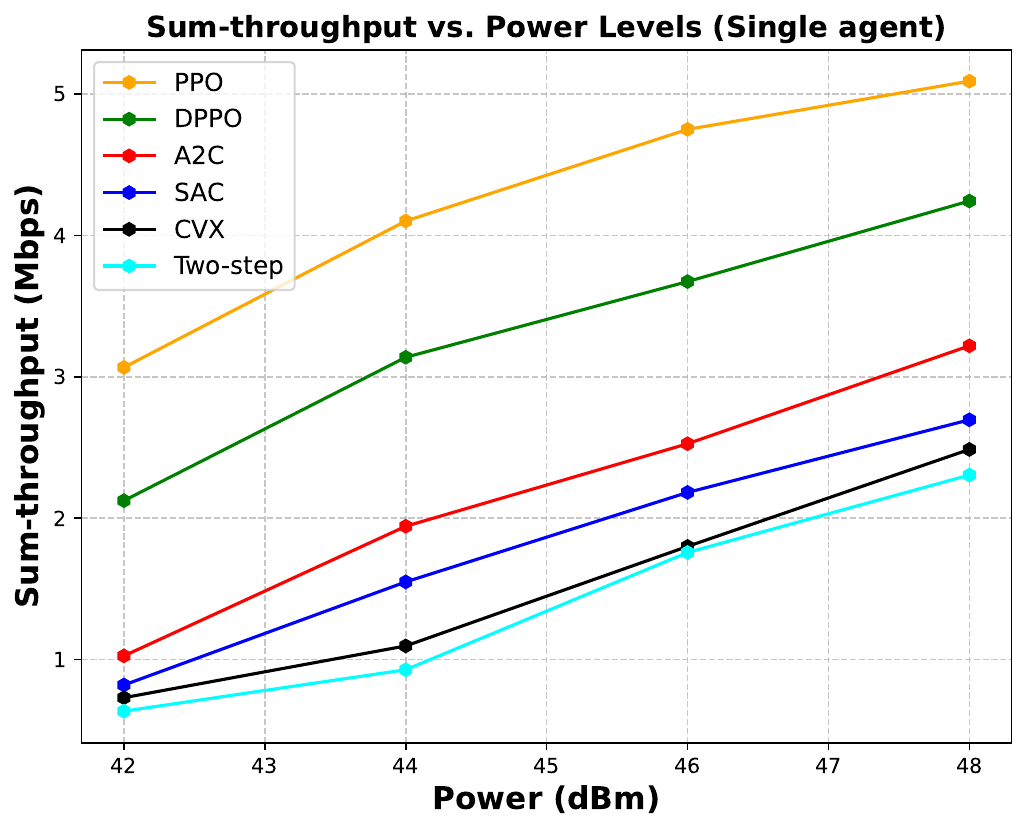}
        \caption{\;\; Comparing Sum-throughput vs. Power levels for DRL Methods and baselines (Single agent).}
        \label{fig3}
    \end{subfigure}

    \caption{Training and evaluation results of SAC, PPO, DPPO and A2C for Single-agent scenario.}
    \label{fig:three_combined}
\end{figure*}

\subsection{Advantage Actor–Critic}
Advantage Actor--Critic (A2C) is a model-free, on-policy actor--critic algorithm for discrete and continuous action spaces. It uses an advantage function to reduce policy gradient variance and performs synchronous updates for stable training. A fully detailed description is provided in~\cite{huang2022a2c}.

\subsection{Proximal Policy Optimization}
Proximal Policy Optimization (PPO) is an actor-critic policy-gradient algorithm that stabilizes training by limiting large policy updates through a clipped surrogate objective. It balances exploration and exploitation while learning a policy that maximizes system throughput in the proposed resource allocation framework. A detailed description is provided in~\cite{schulman2017ppo}.

\subsection{Diffusion-Actor Proximal Policy Optimization}
Diffusion-Actor Proximal Policy Optimization (DPPO) extends PPO by replacing the conventional actor network with a diffusion-based policy generator. Instead of directly predicting actions, the actor iteratively denoises an initial Gaussian noise sample conditioned on the observed network state, yielding a more expressive policy while retaining the standard PPO clipped surrogate objective and critic update. Unlike the original Diffusion PPO in~\cite{DiffusionPPO}, which optimizes the entire diffusion policy through diffusion-specific objectives, the proposed method uses diffusion only as the actor architecture and preserves the conventional PPO training procedure. Therefore, it is more accurately described as PPO with a diffusion-based actor rather than a full diffusion policy.

\subsection{Round-Robin Resource Allocation with Equal Power}
As a low-complexity baseline, we adopt a two-step allocation strategy in which the resource blocks are distributed using a round-robin scheme, and the transmit power is uniformly divided among all users. This baseline provides a fair allocation of resources without exploiting instantaneous channel variations.

\subsection{CVX-Based Equal RB with Power Optimization}
As a convex optimization (CVX) baseline, we consider a scheme in which the resource blocks (RBs) are uniformly distributed among users, while the transmit power is optimally allocated across users using convex programming.  This approach resembles the classical water-filling strategy, where users with stronger channel gains are allocated more power.

\section{Simulation Results}\label{numerical}
In this section, the simulation results of the proposed DRL-based joint resource and power allocation schemes are presented in both single-agent and multi-agent scenarios. The results are examined in a wireless communication environment modeled according to the 3GPP 5G eMBB specifications. The performance of four Actor-Critic algorithms as SAC, PPO, DPPO and A2C is evaluated under identical conditions. The global simulation parameters are summarized in Table~\ref{tab:global_config}. Unless stated otherwise, all experiments share the same environment configuration and hyperparameter settings. 
\begin{table}[!ht]
\centering
\scriptsize 
\setlength{\tabcolsep}{3pt} 
\caption{Global Simulation Configuration.}
\label{tab:global_config}
\begin{tabular}{l c}
\hline
\textbf{Parameter} & \textbf{Value} \\
\hline
Maximum Transmission Power per BS & 46 dBm \\
Minimum Rate QoS & 1 Mbps \\
Carrier Frequency & 3.5 GHz \\
System Bandwidth & 10 MHz \\
Subcarrier Spacing & 30 kHz \\
$\sigma_f$ & 0.7 \\
$\sigma_{sh}$ & 4 dB \\
Number of RBs ($N_{\mathrm{RB}}$) & 100 \\
RB Bandwidth ($B_{\mathrm{RB}}$) & 360 kHz \\
Path Loss Exponent (Urban Macro) & 3.7 \\
Noise Power Density & $-174$ dBm \\
Discount Factor ($\gamma$) & 0.99 \\
Episode Length & 100 \\
Diffusion Denoising Steps & 5 \\
\hline
\end{tabular}
\end{table}
\vspace{-2mm}
\begin{figure}
	\begin{center}
		\includegraphics[scale=0.33]{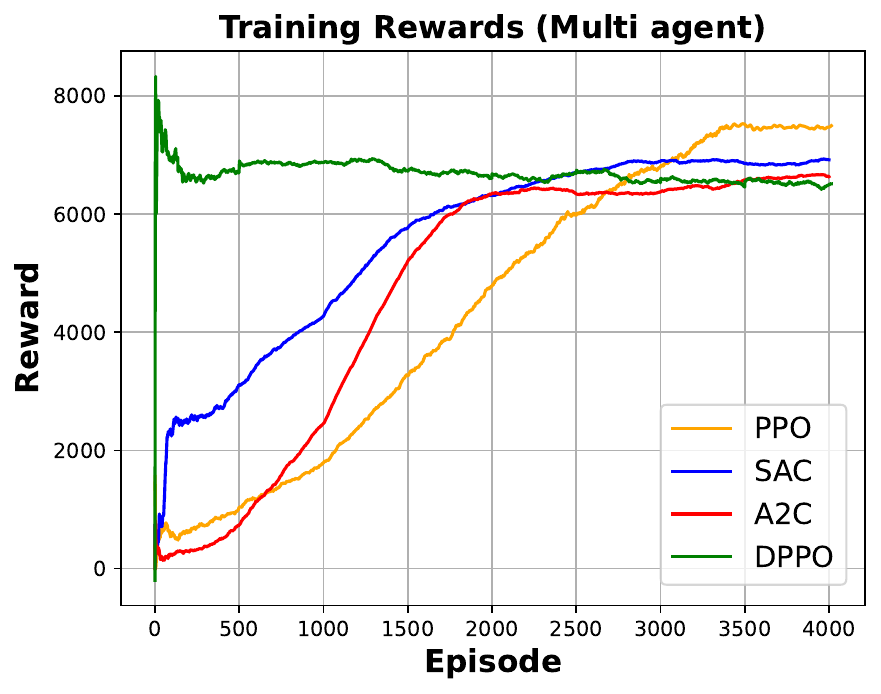}\vspace{-1mm}
		\caption{\;\; Training rewards of SAC, PPO, DPPO and A2C for 5 Users (Multi agent).}\label{fig4}\vspace{-5mm}
	\end{center}

\end{figure}

\subsection{Feasibility of DRL Algorithms}
\begin{figure}
	\begin{center}
		\includegraphics[scale=0.33]{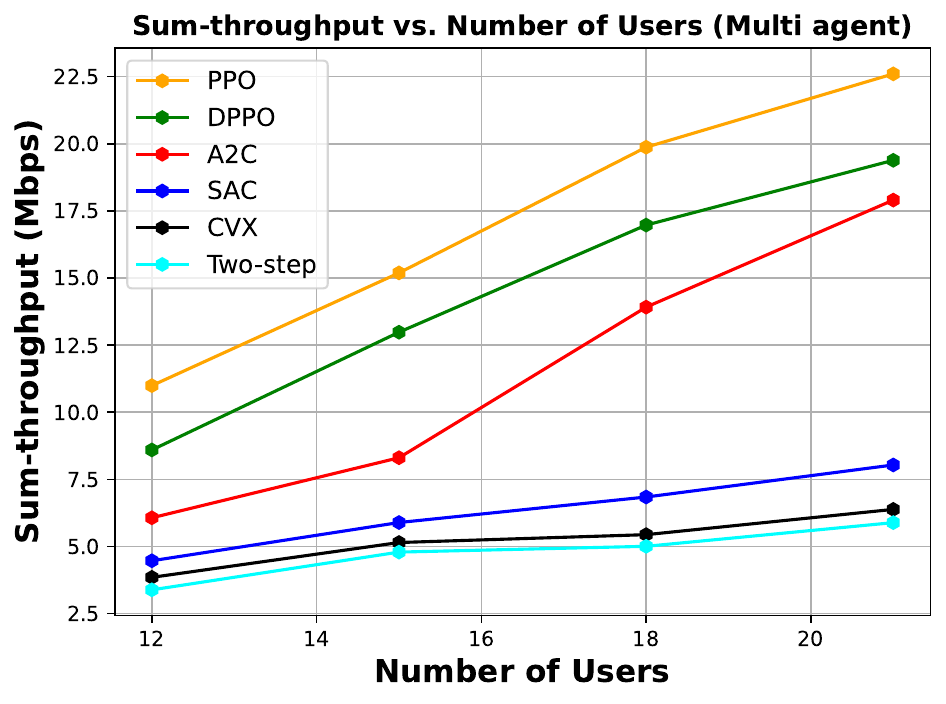}\vspace{-1mm}
		\caption{\;\; Comparing Sum-throughput vs. Number of Users for DRL Methods and baselines (Multi agent).}\label{fig5}\vspace{-5mm}
	\end{center}
\end{figure}

Fig.~\ref{fig1} compares the training rewards of SAC, PPO, A2C, and DPPO. A2C converges fastest owing to its synchronous on-policy updates with larger policy changes. PPO converges more slowly but achieves the highest final reward through its stable clipped policy updates. SAC exhibits the slowest convergence due to its off-policy exploration. DPPO shows a rapid reward increase in early episodes followed by smooth convergence, as its diffusion-based actor explores a broader and smoother action distribution. However, its final reward remains below PPO because the diffusion policy maintains a more conservative action distribution instead of aggressively exploiting the best allocation. Additionally, the considered problem has a relatively compact state space and low-dimensional action space, limiting the benefits of the expressive diffusion policy. Its advantages are expected to become more evident in more complex tasks with higher-dimensional states and actions. Fig.~\ref{fig2} compares the sum-throughput of the DRL agents with the CVX and two-step baselines in the single-agent scenario. All DRL methods outperform the benchmarks, with PPO achieving the highest throughput due to its stable and sample-efficient updates. For example, with nine users, PPO reaches about 9 Mbps, nearly three times the throughput of SAC. Fig.~\ref{fig3} indicates the sum-throughput against transmit power, where PPO consistently provides the best performance, while DPPO follows the same trend with slightly lower throughput. \\
For the multi-agent scenario with three cells and five users per cell, Fig.~\ref{fig4} illustrate that PPO again achieves the highest reward, while SAC and A2C begin converging after about 2000 episodes. DPPO converges faster than other DRL algorithms, demonstrating the stabilizing effect of the diffusion-based policy under inter-cell interference. As shown in Fig.~\ref{fig5}, PPO also achieves the highest and most stable sum-throughput, whereas DPPO has lower reward with improved convergence behavior. The throughput is approximately three times higher than that of the single-agent scenario, demonstrating the effectiveness of on-policy DRL for joint power and PRB allocation in multi-cell O-RAN networks while highlighting the trade-off between convergence speed, stability, and asymptotic performance offered by diffusion-based policy optimization.

\subsection{Complexity and Performance Analysis}
The simulations were conducted in Google Colab (Intel Xeon CPU, 2 vCPUs, 13 GB RAM) using the Stable-Baselines3 library for the single-agent scenario with five users. Table~\ref{tab:complexity} summarizes the computational complexity, training time, and online performance of the DRL algorithms, where $B$ is the mini-batch size, $H$ the number of neurons per hidden layer, $L$ the number of hidden layers, $E$ the PPO optimization epochs, and $D$ the diffusion denoising steps. For 2000 training episodes, although PPO has a higher per-update complexity than A2C, its stable policy optimization results in the shortest training time. SAC requires the longest training time because of its off-policy optimization, while DPPO requires additional computation due to iterative diffusion denoising. During online execution over 20,000 episodes, A2C and PPO achieve the highest decision rates  of 2470 and 2455 decisions/s, respectively, followed by SAC with 1527 decisions/s. Although DPPO has the lowest decisions per second, its inference latency remains below 3 ms, well within the Near-RT RIC control interval. Therefore, all methods satisfy the real-time requirements of O-RAN resource allocation.

\begin{table}[h]
\centering
\caption{Complexity and Performance Analysis of SAC, DPPO, A2C and PPO algorithms.}
\begin{tabular}{|c|c|c|c|}
\hline
\textbf{Algorithm} & \textbf{Complexity per Update} & \textbf{Training Time} & \textbf{Performance}\\
\hline
SAC & $ \approx \mathcal{O}(B \cdot H^2 \cdot L)$ & 4862.74 sec. & 1527 (Dec/s)\\
\hline
DPPO & $ \mathcal{O}(D \cdot E \cdot B \cdot H^2 \cdot L)$ & 587.06 sec. & 370 (Dec/s)\\
\hline
A2C & $ \mathcal{O}(B \cdot H^2 \cdot L)$ & 407.94 sec. & 2470 (Dec/s)\\
\hline
PPO & $ \mathcal{O}(E \cdot B \cdot H^2 \cdot L)$ & 332.67 sec. & 2455 (Dec/s)\\
\hline

\end{tabular}
\label{tab:complexity}
\end{table}

\section{Conclusion}\label{conclud}
This paper evaluated on- and off-policy DRL algorithms for joint PRB and power allocation in O-RAN downlink networks for eMBB users. Using single- and multi-agent frameworks aligned with 3GPP standards, the proposed methods improved spectral efficiency and resource utilization over convex optimization and heuristic baselines. The results show that on-policy DRL achieves more stable learning and higher sum-throughput than off-policy methods, demonstrating the potential of DRL for AI-native radio resource management in future O-RAN systems. Extending the framework to mixed-service scenarios, such as eMBB with URLLC or mMTC, remains future work.

\bibliographystyle{IEEEtran}
\bibliography{ref}

@article{ORANArch,
  title="{{O-RAN-Architecture-Description-v06.00}}",
  author={O-RAN Alliance Working Group 1},
  journal={White paper},
  month ={July},
  year={2022},
  publisher={O-RAN ALLIANCE}
}

@article{benmadani2025deep,
  title={Deep Reinforcement Learning based Dynamic Scheduling for Real-Time Applications in LTE and RAN slicing for eMBB in 5G},
  author={Benmadani, Houssem Eddine and Azni, Mohamed and Alharbi, Turki Essa and Alzaidi, Mohammed S and Tounsi, Mohamed},
  journal={IEEE Access},
  year={2025},
  publisher={IEEE}
}

@article{agarwal2025open,
  title={Open RAN for 6G Networks: Architecture, Use Cases and Open Issues},
  author={Agarwal, Bharat and Irmer, Ralf and Lister, David and Muntean, Gabriel-Miro},
  journal={IEEE Communications Surveys \& Tutorials},
  year={2025},
  publisher={IEEE}
}

@article{oranSlice,
  author={Motalleb, Mojdeh Karbalaee and Shah-Mansouri, Vahid and Parsaeefard, Saeede and López, Onel Luis Alcaraz},
  journal={IEEE Transactions on Network and Service Management}, 
  title="{Resource Allocation in an Open RAN System using Network Slicing}", 
  year={2022},
  volume={},
  number={},
  pages={1-1},
  doi={10.1109/TNSM.2022.3205415}}

@inproceedings{motalleb2023moving,
  title={Moving Target Defense based Secured Network Slicing System in the O-RAN Architecture},
  author={Motalleb, Mojdeh Karbalaee and Benza{\"\i}d, Chafika and Taleb, Tarik and Shah-Mansouri, Vahid},
  booktitle={GLOBECOM 2023-2023 IEEE Global Communications Conference},
  pages={6358--6363},
  year={2023},
  organization={IEEE}
}

@article{motalleb2025towards,
  title={Towards secure intelligent O-RAN architecture: vulnerabilities, threats and promising technical solutions using LLMs},
  author={Motalleb, Mojdeh Karbalaee and Benzaid, Chafika and Taleb, Tarik and Katz, Marcos and Shah-Mansouri, Vahid and Kim, Jaeho},
  journal={Digital Communications and Networks},
  year={2025},
  publisher={Elsevier}
}

@article{ebrahimi2024resource,
  title={Resource management from single-domain 5g to end-to-end 6g network slicing: A survey},
  author={Ebrahimi, Sina and Bouali, Faouzi and Haas, Olivier CL},
  journal={IEEE Communications Surveys \& Tutorials},
  volume={26},
  number={4},
  pages={2836--2866},
  year={2024},
  publisher={IEEE}
}

@inproceedings{rezazadeh2023multi,
  title={A multi-agent deep reinforcement learning approach for RAN resource allocation in O-RAN},
  author={Rezazadeh, Farhad and Zanzi, Lanfranco and Devoti, Francesco and Barrachina-Mu{\~n}oz, Sergio and Zeydan, Engin and Costa-P{\'e}rez, Xavier and Mangues-Bafalluy, Josep},
  booktitle={IEEE INFOCOM 2023-IEEE Conference on Computer Communications Workshops (INFOCOM WKSHPS)},
  pages={1--2},
  year={2023},
  organization={IEEE}
}

@article{betalo2023multi,
  title={Multi-agent deep reinforcement learning-based task scheduling and resource sharing for O-RAN-empowered multi-UAV-assisted wireless sensor networks},
  author={Betalo, Mesfin Leranso and Leng, Supeng and Abishu, Hayla Nahom and Dharejo, Fayaz Ali and Seid, Abegaz Mohammed and Erbad, Aiman and Naqvi, Rizwan Ali and Zhou, Longyu and Guizani, Mohsen},
  journal={IEEE Transactions on Vehicular Technology},
  volume={73},
  number={7},
  pages={9247--9261},
  year={2023},
  publisher={IEEE}
}

@article{mehdaoui2024dynamics,
  title={Dynamics of Resource Allocation in O-RANs: An In-depth Exploration of On-Policy and Off-Policy Deep Reinforcement Learning for Real-Time Applications},
  author={Mehdaoui, Manal and Abouaomar, Amine},
  journal={arXiv preprint arXiv:2412.01839},
  year={2024}
}

@article{malhotra2025deep,
  title={Deep Reinforcement Learning for Dynamic Resource Allocation in Wireless Networks},
  author={Malhotra, Shubham and Yashu, Fnu and Saqib, Muhammad and Mehta, Dipkumar and Jangid, Jagdish and Dixit, Sachin},
  journal={arXiv preprint arXiv:2502.01129},
  year={2025}
}

@inproceedings{srinivasan2024multi,
  title={Multi-agent reinforcement learning approach scheduling for in-X subnetworks},
  author={Srinivasan, Ashvin and Singh, Ugrasen and Tirkkonen, Olav},
  booktitle={2024 IEEE 100th Vehicular Technology Conference (VTC2024-Fall)},
  pages={1--7},
  year={2024},
  organization={IEEE}
}

@article{alwarafy2022hierarchical,
  title={Hierarchical multi-agent DRL-based framework for joint multi-RAT assignment and dynamic resource allocation in next-generation HetNets},
  author={Alwarafy, Abdulmalik and Ciftler, Bekir Sait and Abdallah, Mohamed and Hamdi, Mounir and Al-Dhahir, Naofal},
  journal={IEEE Transactions on Network Science and Engineering},
  volume={9},
  number={4},
  pages={2481--2494},
  year={2022},
  publisher={IEEE}
}

@techreport{3gpp38901,
  author       = {{ETSI}},
  title        = {{Study on channel model for frequencies from 0.5 to 100 GHz}},
  institution  = {European Telecommunications Standards Institute (ETSI)},
  type         = {Technical Report},
  number       = {TR 138 901 V16.1.0},
  year         = {2020},
  month        = {Nov.}
}

@article{sohaib2025optimizing,
  title={Optimizing URLLC in open RAN: A deep reinforcement learning-based trade-off analysis},
  author={Sohaib, Rana Muhammad and Shah, Syed Tariq and Jamshed, Muhammad Ali and Onireti, Oluwakayode and Yadav, Poonam},
  journal={IEEE Communications Standards Magazine},
  year={2025},
  publisher={IEEE}
}

@article{schulman2017ppo,
  title={Proximal policy optimization algorithms},
  author={Schulman, John and Wolski, Filip and Dhariwal, Prafulla and Radford, Alec and Klimov, Oleg},
  journal={arXiv preprint arXiv:1707.06347},
  year={2017}
}

@article{haarnoja2018sac,
  title={Soft actor-critic algorithms and applications},
  author={Haarnoja, Tuomas and Zhou, Aurick and Hartikainen, Kristian and Tucker, George and Ha, Sehoon and Tan, Justin and Kumar, Vitchyr and Zhu, Haoran and Gupta, Aravind and Abbeel, Pieter and Levine, Sergey},
  journal={arXiv preprint arXiv:1812.05905},
  year={2018}
}

@article{huang2022a2c,
  title={A2C is a special case of PPO},
  author={Huang, Shengyi and Kanervisto, Anssi and Raffin, Antonin and Wang, Weixun and Ontan{\'o}n, Santiago and Dossa, Rousslan Fernand Julien},
  journal={arXiv preprint arXiv:2205.09123},
  year={2022}
}

@inproceedings{tsampazi2023comparative,
  author    = {Maria Tsampazi and Salvatore D'Oro and Michele Polese and Leonardo Bonati and Gwenael Poitau and Michael Healy and Tommaso Melodia},
  title     = {A Comparative Analysis of Deep Reinforcement Learning-based xApps in O-RAN},
  booktitle = {GLOBECOM 2023-2023 IEEE Global Communications Conference (GLOBECOM)},
  year      = {2023},
  pages     = {1638--1643},
  organization = {IEEE}
}

@inproceedings{DiffusionPPO,
  title={Diffusion Policy Policy Optimization},
  author={Ren, Allen and Lidard, Justin and Ankile, Lars and Simeonov, Anthony and Agrawal, Pulkit and Majumdar, Anirudha and Burchfiel, Benjamin and Dai, Hongkai and Simchowitz, Max},
  booktitle={Proceedings of the International Conference on Learning Representations (ICLR)},
  year={2025}
}
\end{document}